\documentclass[a4paper]{cas-sc}
\usepackage[authoryear]{natbib}

\def\tsc#1{\csdef{#1}{\textsc{\lowercase{#1}}\xspace}}
\tsc{WGM}
\tsc{QE}
\tsc{EP}
\tsc{PMS}
\tsc{BEC}
\tsc{DE}
\usepackage{lineno}
\ExplSyntaxOn
\bool_gset_true:N \g_stm_nologo_bool
\cs_set:Npn \__first_footerline:
{
  \group_begin:
  \small
  \sffamily
  \__short_authors: :~
  { \rmfamily \itshape Accepted~manuscript,~Icarus~445~(2026)~116862 }
  \group_end:
}
\ExplSyntaxOff

\begin{document}
\let\WriteBookmarks\relax
\def\floatpagepagefraction{1}
\def\textpagefraction{.001}

\shorttitle{HCM Family Detection Efficiency}
\shortauthors{A. Marshall-Lee et~al.}

\title [mode = title]{Characterising the Efficiency of the Hierarchical Clustering Method}

\author[AOP,QUB]{Andrew Marshall-Lee}[orcid=0009-0008-5813-5270]
\cormark[1]
\ead{andrew.marshall-lee@armagh.ac.uk}
\credit{Conceptualisation, Methodology, Software, Validation, Formal Analysis, Investigation, Writing - Original Draft, Writing - Review and Editing, Visualisation}

\author[AOP]{Apostolos Christou}[orcid=0000-0002-3941-6586]
\ead{apostolos.christou@armagh.ac.uk}
\credit{Supervision, Resources, Methodology, Writing - Review and Editing}

\author[Nice, Leicester]{Marco Delbo}[orcid=0000-0002-8963-2404]
\ead[URL]{https://www.oca.eu/en/marco-delbo}
\credit{Conceptualisation, Resources, Writing - Review and Editing}

\author[AOP,QUB]{Alice Humpage}[orcid=0009-0003-1252-6528]
\ead{alice.humpage@armagh.ac.uk}
\credit{Writing - Review and Editing, Visualisation}

\author[SWRI]{Rogerio Deienno}[orcid=0000-0001-6730-7857]
\ead[URL]{https://www.boulder.swri.edu/~rdeienno}
\credit{Resources, Data Curation}

\author[SWRI]{Kevin Walsh} [orcid=0000-0002-0906-1761]
\ead[url]{https://www.boulder.swri.edu/~kwalsh}
\credit{Resources, Data Curation}

\affiliation[AOP]{organization={Armagh Observatory and Planetarium},%
            addressline={College Hill}, 
            city={Armagh},
            postcode={BT61 9DG}, 
            state={County Armagh},
            country={United Kingdom}}
\affiliation[QUB]{organization = {Department of Physics and Astronomy, Queen's University Belfast}, 
addressline={University Rd},
            city={Belfast},
            postcode= {BT7 1NN}, 
            state={County Antrim},
            country={United Kingdom}}

\affiliation[Nice]{organization={Observatoire de la Côte d'Azur},%
            addressline={CNRS-Lagrange, Université Côte d'Azur}, 
            city={Nice Cedex 4},
            postcode={06034}, 
            country={France}}
\affiliation[Leicester]{organization={School of Physics and Astronomy},%
            addressline={University of Leicester}, 
            city={Leicester},
            postcode={ LE1 7RH}, 
            country={United Kingdom}}
\affiliation[SWRI]{organisation = {Department of Space Studies, Southwest Research Institute,},
            addressline={1050 Walnut St.}, 
            city={Boulder},
            postcode={CO 80302}, 
            state={Colorado},
            country={USA}}

\nonumnote{Accepted manuscript of the article published in Icarus 445 (2026) 116862, \url{https://doi.org/10.1016/j.icarus.2025.116862}. \copyright\ 2026. This manuscript version is made available under the CC-BY-NC-ND 4.0 license \url{https://creativecommons.org/licenses/by-nc-nd/4.0/}.}

\begin{abstract}
The Hierarchical Clustering Method (HCM) is the de-facto clustering algorithm in the search for groups of
``family'' asteroids that were formed due to the breakup of a larger parent body. In this work, we feed to the HCM a number of synthetic asteroid families at different positions in the main belt and of different dynamical ages. We then measure how effectively the algorithm can recover the family members, while minimising the inclusion of non-family members. 
The three metrics of ``accuracy'', ``precision'', and ``recall'' were used to characterise the HCM efficiency. The most important factor in the HCM's ability to cluster families was found to be 
the relative number density between the family and the asteroid background it is situated in. We compared families to the background in a parameter space defined by proper orbital elements semi-major axis, eccentricity, and inclination (a, e, i), and for families approximately four times denser than the background $\sim$50\% of
the original family is recovered independently of age. However, to reach these relative densities for families older than 2 Gyr it was necessary to artificially reduce the synthetic background population. We conclude that older families would be all but undetectable in the real main belt, using the HCM.

\end{abstract}

\begin{keywords}
Asteroids \sep Asteroid, dynamics
\end{keywords}

\maketitle
\section{Introduction}
In the early 1900s, \citet{Hirayama1918} showed that asteroids with similar orbital characteristics were clustered in the three-dimensional space of semi-major axis, eccentricity, and inclination. Asteroids within these groups were considered ``probably of common origin'' and they are now known as asteroid families \citep{Nes2015,Novakovi2022}. Families can originate from the collisional \citep{Bottke2005}, rotational \citep{Jacobson2014, Richardson1998, Walsh2011}, or tidal \citep{Granvik2024, Richardson1998} disruption of a parent body, though this work focuses on collisionally-produced families. The study of families is important for understanding the different stages in the evolution of our Solar System, such as the dating of the giant planet instability \citep{Avdellidou2024}, the collisional chronology of the main belt \citep{Spoto2015}, the bombardment history of the planets and moons of our solar system \citep{Bottkejr2005-mg}, and the role of extraterrestrial material in the emergence and evolution of life on Earth \citep{Changela2024,Morbidelli2010}.

 While main belt asteroids collide at typical relative velocities of 1-10 km$\mbox{s}^{-1}$ \citep{Bottke1994}, numerical simulations of family formation events \citep{Michel2001} show average ejecta velocities between 90-128 m$\mbox{s}^{-1}$. Therefore, fragments of a disrupted parent asteroid cluster near that parent body in the space of orbital elements \citep{Bolin2017} and form collisional families. While predominantly found in the main belt, families have also been identified among the Jupiter Trojans \citep{Vokrouhlick2024b}, the Kuiper Belt  \citep{Brown2007, Levison2008}, and even among the Mars Trojans \citep{Christou2013}. In the near-Earth object (NEO) population, gravitational perturbations from the terrestrial planets limit the coherence lifespan of orbital clusters to tens of kiloyears \citep{Fu2005,  Humpage2024, Schunov2014}. Nonetheless, there is also evidence of young pairs from recent breakups within the NEO population \citep{Moskovitz2019}.
 
The non-gravitational Yarkovsky force \citep{Bottke2006,Opik1951, Vok2015} evolves the orbital semi-major axis $a$ of asteroids with diameter $D$ at a rate $da/dt \propto D^{-1}$  so that prograde-rotating asteroids have $da/dt > 0$ while retrograde-rotating ones have $da/dt <0$. As fragments disperse, they also encounter orbital resonances with the planets that change their orbital eccentricity $e$ and inclination $i$, but not $a$. So any dense clusters will disperse with time and blend into the background. Thus, families become harder to identify as they age \citep{Vokrouhlick2006}.

Many families have been identified by a single-linkage hierarchical clustering algorithm known as the Hierarchical Clustering Method (HCM) \citep{Zappala1990,Zappala1994}. The HCM searches for asteroid groupings in the space of proper orbital elements: semi-major axis, eccentricity, and inclination, with significant separation in the space from the local background. For families where the Yarkovsky effect has significantly dispersed the fragment orbits, the ``V-shape'' method can be used to identify the families \citep{Bolin2017Vshape,Delbo2017}. This technique takes its name from the characteristic form of the dependence between the inverse of the size $D$ and semi-major axis distance $\Delta a$ from the family centre. By measuring the slopes of the V-shape, one can estimate the family age if the Yarkovsky drift rate $\dot{a}$ is known. \citet{Spoto2015} measured the ages of 37 collisional families and found that $\sim$70\% were $\leq$1 Gyr old. 

This apparent lack of older families might either be caused by the inability of contemporary techniques to identify and date them accurately, or may instead be a real feature of our solar system, an outcome with important cosmogonical implications. Furthermore, there exists the phenomenon of family ``halos'', asteroids surrounding some families in orbital space \citep{Milani2014} with colours similar to family core asteroids \citep{Parker2008}. This begs the question of whether halo asteroids are in reality misclassified family asteroids, a possibility investigated for the Eos family by \citet{broz2013} and for the Erigone family by \citet{Carruba2015}. If halos are non-physical and arise from inherent limitations in clustering techniques, it is crucial to identify and quantify these effects in preparation for the next generation of asteroid surveys.

The Vera C. Rubin Observatory's Legacy Survey of Space and Time (LSST) would increase the number of observed asteroids six-fold \citep{Ivezi2019} and inaugurate a new era in asteroid population studies. This massive influx of new data will push family identification techniques to their limits and is already proving to be a catalyst for the development of new tools suited to handling much larger datasets than ever before, such as artificial neural network-based clustering and categorisation algorithms \citep{Carruba2022, Novakovi2022, Vujicic2020}.

\citet{Deienno2021} performed a comprehensive evaluation of the V-shape algorithm as a family identification method, studying its sensitivity to the dependent parameters as well as the asteroid family properties. Using as input a synthetic asteroid family with an initial velocity dispersion of $20$ m$\mbox{s}^{-1}$ evolved over billions of years, the study quantified detection efficiency for different family ages and the relative asteroid density of the family vs the background. Families $\gtrsim$3 Gyr old were detected with $\leq$50\% efficiency, making them challenging to identify while families between 0.5 and 2.5 Gyr old were detected with $\geq$80\% efficiency. The effectiveness of the V-shape method was also found to be highly dependent on the family V-shape slope while variations in the Size Frequency Distribution (SFD) had minimal impact. A key factor affecting the detection efficiency was found to be the density contrast between family and background. 

\citeauthor{Deienno2021} also successfully demonstrated effectiveness of the method for different family ages. Along with the already known Baptistina family \citep{Masiero2012}, they detected the Zita and Athor primordial families, which are embedded within younger families \citep{Athanasopoulos2024, Avdellidou2022, Delbo2019}. 

The present work aims to similarly investigate the effectiveness of the HCM in identifying asteroid families, and quantify HCM performance for families of different ages and in different locations of the main belt. Using a test set of synthetic asteroids with {\it a priori} known parentage allows for an objective determination of algorithmic efficiency, yielding important lessons that should apply to real main belt asteroids. The paper plan is as follows: In the next section we present a review of the HCM algorithm and summarise the track record of its application to the family identification problem. In Section 3, we describe the set of synthetic asteroids to which the HCM is applied and the tools used to quantify algorithmic efficiency. Section 4 describes our results while in Section 5 we present our conclusions.

\section{The Hierarchical Clustering Method}
The HCM is a ``single-linkage'' clustering algorithm \citep{Gower1969,Sneath1957} that is initialised by designating a central body and measuring the distance between that body and every other sample. All bodies within a specified distance are associated into a cluster and then used as the start of branches. The distance between every new cluster member and the rest of the sample is measured again and any other bodies within the specified distance from any of the branches are added to the cluster. The process repeats until all the branches have been searched and no other bodies from the sample are within the specified distance.

In the context of asteroid families the HCM is applied in the space of proper orbital elements: semi-major axis, eccentricity, and inclination. The distance between any two asteroids in this space is a measure of the relative orbital velocity between the asteroids. If we consider the formation of the family from the collisional disruption of a large parent body then the osculating orbital element differences can be described as functions of this velocity \citep{Brouwer1951AJ,Zappala1984}:
\begin{equation}\label{eq1}
   \frac{\delta a}{a}= \frac{2}{na} \delta \vec{v_t}
\end{equation}
\begin{equation}\label{eq2}
   \delta e = \frac{2\cos{f}}{na}\delta \vec{v_t}+\frac{\sin{f}}{na} \delta \vec{v_r}
\end{equation}
\begin{equation}\label{eq3}
   \delta i = \frac{\cos{\left(\omega + f\right)}}{na} \delta \vec{v_{p}}
\end{equation}
where $a$, $e$, $i$, $\omega$, and $f$ are respectively the osculating semi-major axis, eccentricity, inclination, argument of perihelion and true anomaly of the orbit, $n$ is the mean motion and $na$ the heliocentric velocity for a circular orbit. The different notation $(t, r, p)$ for $\vec{v}$ represents the velocity components ``along-track'' and radially to the orbital motion, and in the perpendicular out-of-plane direction. In this proper element space a distance function can be written as the magnitude of the velocity difference:
\begin{equation}\label{eq: 4}
    \delta v = na \sqrt{k_1 (\delta a'/a')^2 + k_2 (\delta e')^2 + k_3 (\delta i')^2}
\end{equation}
where $k_{1,2,3}$ are numerical coefficients, and primed quantities (e.g $a'$) represent the proper elements. These proper elements are found by squaring Eqs.~\ref{eq1}, \ref{eq2} and \ref{eq3} and averaging over $f$ and $\omega+f$. Substituting the velocity components gives
\begin{equation}\label{eq: 4b}
    \delta v = \sqrt{x \delta\vec{v_t}^2 + y \delta\vec{v_r}^2 + z \delta\vec{v_p}^2}
\end{equation}
 with $x = (4k_1+2k_2)$, $y = k_2/2$, and $z = k_3/2$. By averaging over the osculating elements we see that the coefficients are not equally weighted for each proper element and therefore cannot all equal unity. \citet{Zappala1990} sets the values of $k_{1, 2, 3}$ to 1.25, 2, and 2 as standard coefficients. %
 
 An asteroid is considered part of the family by the HCM when the calculated velocity difference $D$ between a family member and another body is less than a designated ``cut-off'' velocity ${V_c}$ in m$\mbox{s}^{-1}$. Using the distance metric derived in Eq. \ref{eq: 4}, with the $k_{1, 2, 3}$ coefficients the selection criterion for the HCM is written as:
\begin{equation}\label{eq: 5}
    \begin{aligned}
       D = na\sqrt{1.25\left(2\frac{a'_1-a'_2}{a'_2+a'_1}\right)^2 + 2 (e'_1-e'_2)^2 + 2(\sin{i'_1} - \sin{i'_2})^2}
    \end{aligned}
\end{equation}

Determining the cut-off velocity ${V_c}$ is central to the success of the HCM, as an ideal choice maximises inclusion of family members and exclusion of interlopers, which are background asteroids misclassified as family members. For compact families, the number of asteroids collected at each step in the procedure can be recorded as a function of cut-off velocity. A large change or ``jump'' in this number between HCM steps, leading to ever larger jumps, implies the formation of an elongated grouping or ``chain'' that branches off into the background. To optimise the choice of $V_{c}$ \citet{Zappala1990} introduced the ``quasi-random level (QRL) into the HCM algorithm. Defined as the value of ${V_c}$ which, when applied to a synthetic population with the same statistical properties as the sample of real asteroids, branches off into the background. Clusters of real asteroids with significantly smaller values of ${V_c}$ than the QRL are considered real associations.

\citet{Nesvorn2002} expanded upon this approach in assessing the statistical significance of the Karin family, by applying the HCM to 1,000 randomly-generated orbital distributions modelled after the Koronis family that contains Karin. From the few 10s of objects captured by the HCM within these random populations, they concluded that at $V_c = 15\mbox{ ms}^{-1}$ Karin \cite[$N_{\rm f}=541$;][]{Nes2015} was statistically significant at $>$99.9\% confidence. Highlighting these statistically significant groups was also used to define the de-facto standard family catalogues presented in \citet{Nes2015,Nesvorn2024}.

In \citet{Bro2011}, where the HCM was run with varying $V_c$ and the number of bodies was recorded, it is shown that the number of real family asteroids returned at low $V_c$ steadily increases with $V_c$ until merging with the background results in a large jump in captured asteroids. On the other hand, in synthetic asteroid sets the same large jump is observed at high $V_c$ and with no steady increase in their number. This was utilised in the ``randombox'' method \citep{Rozehnal2016} to verify statistically significant clusters. 
In this method, asteroids are randomly placed in three boxes of equal volume in orbital space, one at the family centre and the other two above and below it in $\sin(i)$ to estimate the probability that the central box has more asteroids than its surroundings. These same boxes were then placed over real clusters, and if the proportions of asteroids in these boxes had low probability, generally between $1\times10^{-3}$ and $1\times10^{-5}$ of occurring by chance, the cluster was deemed statistically significant. In significant clusters the HCM was run multiple times with increasing $V_c$. From this, a dependence between $N_f$ and $V_c$ was found and a maximum number of members was estimated. The $V_c$ value capturing the same maximum number of asteroids in the real belt was selected. 

\citet{Vokrouhlick2006} incorporates family SFD information into the problem of optimising the cut-off velocity. As the HCM is applied and ${V_c}$ increases, asteroids with ever higher absolute magnitude $H$ are considered by the algorithm. The family absolute magnitude distribution is approximated by a power law of the form $N(<H) \propto 10^{~b H}$ fitted to the set of core family members with 12$\lesssim$$H$$\lesssim$15 to estimate $b$. A change in $b$ between HCM steps indicates that a significant number of interlopers have been included and the $V_c$ preceding the largest slope change is the ideal value used to define the family.

 Mitigating the issue of interlopers is perhaps the single largest challenge when clustering asteroids into families. \citet{Migliorini1995} proposed that an interloper fraction of 10\% within a family is an acceptable outcome when applying the HCM. Reducing the cut-off velocity reduces the number of chains and of interlopers but, at the same  time, leads to family asteroids far from the core being excluded. 

To reduce the inclusion of interlopers gathered through chaining, physical properties such as albedo, photometric colour, and spectral classification may be used to distinguish between family and non-family asteroids on the assumption that families are compositionally homogeneous. \citet{Parker2008} extended the HCM to include Sloan Digital Sky Survey (SDSS) colours, and \citet{Carruba2013} further advanced this approach by integrating albedo measurements. Inclusion of these additional parameters expands the dimensionality of the HCM, reducing spurious linkages by effectively increasing the distance between asteroid groupings in problem space. However, the ever increasing size of asteroid catalogues makes the separation between families and background harder to define, necessitating further post-processing to validate clusters identified by the HCM.

For example, \citet{Novakovi2017} identified the Tamara family by isolating low surface albedo C-type asteroids from the high albedo S-type Phocaea population. \citet{Nesvorn2024} underscores the role of expert judgement in minimising interloper uptake, with independent assessments by multiple researchers followed by reconciliation of discrepancies. The robustness and internal consistency of the family groupings were tested using SDSS photometric data \citep{Ivezic2001, Parker2008} and WISE albedo measurements \citep{Nugent2015}. In the present work, no interlopers were removed during the HCM, as their presence is central to our characterisation of efficiency.

\section{Methodology}
\subsection{Synthetic populations of family and non-family asteroids}
In this work all asteroids were drawn from a synthetic population and perfectly labelled as either family or background beforehand. This allows us to optimise our choice of ${V_c}$, where we select a value which maximises the value of the metric ``accuracy'', which is discussed in detail in Section~\ref{Quantifying Efficiency}.
The synthetic asteroid sets we use are an expanded sample from those in \citet{Deienno2021}. The sample has been increased to $\sim$70,000 asteroids that cover the whole main belt, whereas in \citeauthor{Deienno2021} the sample size was 10,000 and covered the inner main belt. Background asteroids in that work were generated using the procedure by \citet{Tsirvoulis2018} whereby known families are removed from the ``pristine zone'' between 2.82 au and 2.96 au, and the remaining sample used to define the SFD of background asteroids. The background objects were then integrated for 100 Myr with the {\tt swift rmvs3} integrator \citep{Levison1994, Levison2013} under a model solar system with the eight planets and an implemented diurnal Yarkovsky drift defined in \citet{Walsh2013}. The present-day orbits of each planet were used as starting conditions for the simulations. 
Quasi-proper elements for the asteroids were estimated by averaging the measured osculating orbital elements $(a, e, i)$ during the last 10 Myr of evolution.

\begin{figure}[h]  
    \centering
    \includegraphics[width=\textwidth]{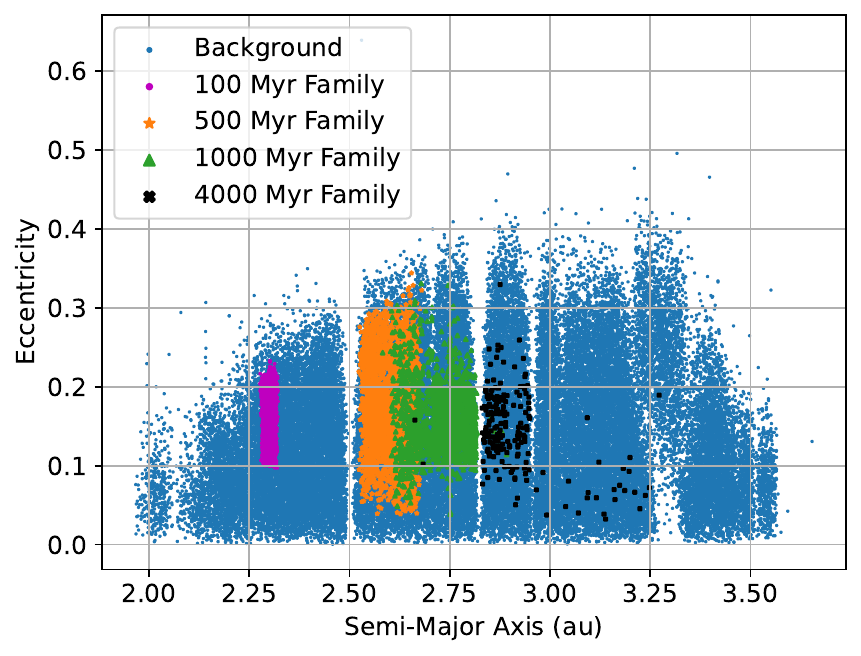}
    \caption{An example set of the synthetic families and background asteroids by \citet{Deienno2021} used in this work. The figure shows four synthetic families in different locations and ages placed in the synthetic main belt, and each point represents an asteroid.}
    \label{fig:family_dispersion}
\end{figure}

\citet{Deienno2021} generated four synthetic families together with a synthetic background set and placed them at four different locations within the main belt: 2.3, 2.6, 2.75, and 2.9 au. Families with initial population size $N_f$=3000 were generated by sampling the SFD of the 163 Erigone family, the largest and arguably best studied C-type family in the inner main belt \citep{2015Icar..247..191B, Carruba2008,Carruba2015,Spoto2015}. Figure \ref{fig:family_dispersion} presents a sample of these families placed in the synthetic background. 
The initial dispersion velocity of synthetic family members was set at 20 m$\mbox{s}^{-1}$ and the Yarkovsky drift was calculated by assigning to each object a random obliquity between $0^{\circ}$ and $180^{\circ}$. Each family was then integrated for up to 4.5 Gyr and snapshots were taken at 13 distinct epochs from 10 Myr to 4.5 Gyr. Orbits of family asteroids were integrated under the same solar system model as the background asteroids. 

\subsection{Simulating family depletion over time}\label{simulating family depletion}
To simulate the collisional and dynamical evolution of each synthetic family, the number of family members was artificially reduced as a function of age, using the algorithm in \citet{Bottkejr2005-mg,Bottke2005} where an asteroid is lost from the family either by a catastrophic collision or by an encounter with a planetary mean motion resonance that ejects it from the main belt. To determine whether to remove the asteroid from the simulation, asteroids were assigned a random number, at each time step, based on their collisional and dynamical lifetimes. The collisional lifetime in particular depends on the inverse of the  diameter, so that collisional disruption depletes smaller asteroids faster than large asteroids. %

Gradual orbital dispersion of the family over time together with removal of family members was used to reproduce the low asteroid density within older families in the main belt \citep{Delbo2017}. The addition of new asteroids due to fragmentation of large family asteroids was not considered in the simulations. As we will see, this does not cause significant problems in this work, as the focus is on asteroid density within a family.
\subsection{HCM optimisation: Accuracy, Precision and Recall}\label{Quantifying Efficiency}
\begin{figure}[h]  
	\centering 
	\includegraphics[width=\textwidth]{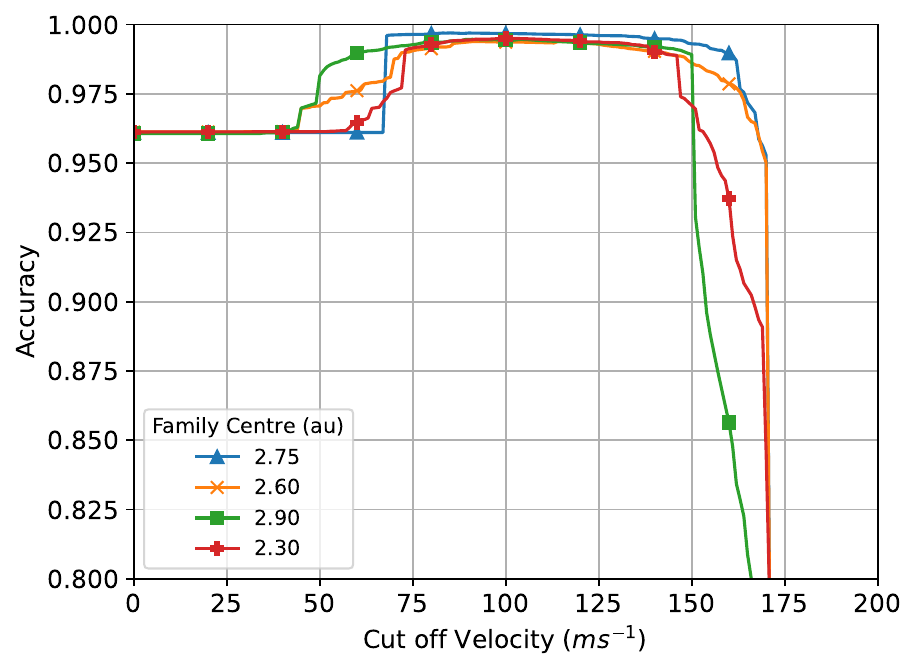}	
	\caption{Accuracy as a function of ${V_c}$. Each line represents one of four synthetic families aged to 100 Myr.} 
	\label{Acc_Vcut_eg}%
\end{figure}

Figure~\ref{Confusion_Matrix} illustrates how HCM outcome relates to the available {\it a priori} information. A synthetic asteroid may be classified as: a ``true positive'', a family member identified as such by the HCM; a ``false positive'', a background object incorrectly identified as a family member; a ``true negative'', a background object identified as such by the HCM; and a ``false negative'', a family asteroid misidentified as a background object.
\begin{figure}[]  
	\centering 
	\includegraphics[width=\textwidth]{Figures/Confusion_Matrix.pdf}	
	\caption{Matrix of different labels and possible outcomes within the HCM survey} 
	\label{Confusion_Matrix}%
\end{figure}
Accuracy is algorithmically defined as 
\begin{equation}
    \mbox{Accuracy} = \frac{tp+tn}{tp+fp+tn+fn}
\end{equation}
where $tp, fp, tn, fn$ are the respective numbers of true positives, false positives, true negatives, and false negatives. Accuracy quantifies completeness of the set of objects the HCM identifies as family asteroids. Since all asteroids are labelled beforehand, accuracy can be calculated for each HCM step. The $V_c$ that maximises accuracy is our `ideal' value, $V_{c, \mathrm{ideal}}$. Fig.~\ref{Acc_Vcut_eg} shows how accuracy varies with respect to cut-off velocity. We see three phases, the ``pre-family''  phase where the HCM only gathers the parent body and accuracy is stagnant. A ``family'' phase in which accuracy rises with $V_c$ as the HCM starts gathering more family members at a higher rate than interlopers. Finally there is a ``post-family'' phase where the HCM starts gathering more interlopers than family, and accuracy drops.

Accuracy cannot be used to quantify the HCM efficiency as its value depends on the number of objects in the synthetic background. We use it to find $V_{c, \mbox{ideal}}$, and measure the two background-independent metrics ``recall'' and ``precision'':
\begin{equation}
    \mbox{Precision} = \frac{tp}{tp+fp}
\end{equation}
\begin{equation}
    \mbox{Recall} = \frac{tp}{tp+fn}
\end{equation}
to calculate algorithmic efficiency.
Recall is the ratio of true positives over total labelled family asteroids, and measures how well the algorithm retrieves the population we want to find, while precision is the ratio of true positives over all positives. Note that the calculation of precision does not involve any objects outside the domain defined by the choice of $V_{c,\mathrm{ideal}}$. 
In a high precision, high recall result, the HCM correctly identifies most family asteroids, while keeping the number of interlopers low. High precision but low recall implies that most asteroids agglomerated by the HCM are true family asteroids, but a significant fraction of the family is missed. Conversely, a high recall but low precision outcome successfully agglomerates most of the family but with a significant number of interlopers included.

\subsection{The HCM and asteroid number density}\label{Asteroid Density}
The number density of family asteroids relative to background asteroids gradually decreases as asteroid families disperse over time due to the Yarkovsky effect \citep{Vok2015}. To study how the density evolution affects HCM outcome, we calculate the relative density of each family vs the local background by first determining the family mean $x_{\mathrm{f},\mu}$ and standard deviation $\sigma_{x,\mathrm{f}}$ for $x$=$a$, $e$ or $i$. In this way, the family volume occupied in orbital element space was defined by the rectangular box spanning the full range of family asteroid values for each proper element:
\begin{equation}
V_{\mathrm{f}} = (a_{\mathrm{f,max}} - a_{\mathrm{f,min}}) \times (e_{\mathrm{f,max}} - e_{\mathrm{f,min}}) \times (i_{\mathrm{f,max}} - i_{\mathrm{f,min}})
\end{equation}
The background population was calculated at the intersection of two boxes centred on the family and of respective sizes 3$\times$ and 5$\times$ the family standard deviation along the $a$ axis so that
\begin{align}
a_{\mathrm{f},\mu} - a_{5\sigma,\mathrm{f}} &\leq a_{\mathrm{bg}} \leq a_{\mathrm{f},\mu} - a_{3\sigma,\mathrm{f}} \\
\text{or} \quad
a_{\mathrm{f},\mu} + a_{3\sigma,\mathrm{f}} &\leq a_{\mathrm{bg}} \leq a_{\mathrm{f},\mu} + a_{5\sigma,\mathrm{f}}\mbox{.}
\end{align}
In eccentricity and inclination the box widths are the same as for the family, i.e.
\begin{align}
e_{\mathrm{f,min}} &\leq e_{\mathrm{bg}} \leq e_{\mathrm{f,max}} \\
i_{\mathrm{f,min}} &\leq i_{\mathrm{bg}} \leq i_{\mathrm{f,max}}
\end{align}
The background volume $V_{\mathrm{bg}}$ was calculated by adding the volumes of the side regions, each of width $2\sigma_{a,\mathrm{f}}$
\begin{equation}
V_{\mathrm{bg}} = 2 \times (5\sigma_{a,\mathrm{f}} - 3\sigma_{a,\mathrm{f}}) \times (e_{\mathrm{f,max}} - e_{\mathrm{f,min}}) \times (i_{\mathrm{f,max}} - i_{\mathrm{f,min}})
\end{equation}

The family and background volume densities were calculated by dividing the number of asteroids $N$ by the volume $V$ of the corresponding region
\begin{align}
\rho_{\mathrm{f}} &= \frac{N_{\mathrm{f}}}{V_{\mathrm{f}}} \\
\rho_{\mathrm{bg}} &= \frac{N_{\mathrm{bg}}}{V_{\mathrm{bg}}}
\end{align}
and finally the relative density (or density contrast) is given by
\begin{equation}
\bar{\rho}= \frac{\rho_{\mathrm{f}}}{\rho_{\mathrm{bg}}}
\end{equation}
To ensure that the family and background regions are interloper-free for density measurement, background asteroids within the family regions were excluded in calculating $N_{\mathrm{bg}}$. Likewise, family members in the background regions were excluded in calculating $N_{\mathrm{f}}$.

\section{Results}\label{Results}
\subsection{HCM outcomes for synthetic asteroids}
We applied the HCM to the synthetic asteroid population described in the previous section. For each synthetic family, the cut-off velocity $V_{c}$ was raised incrementally until all asteroids were successfully classified by the HCM, at which point the accuracy at each $V_{c}$ step was calculated. The ideal velocity cut-off, $V_{c, \mathrm{ideal}}$, was then determined as the $V_c$ at peak accuracy.
\begin{figure}[h]
    \centering
        \includegraphics[width=\textwidth]{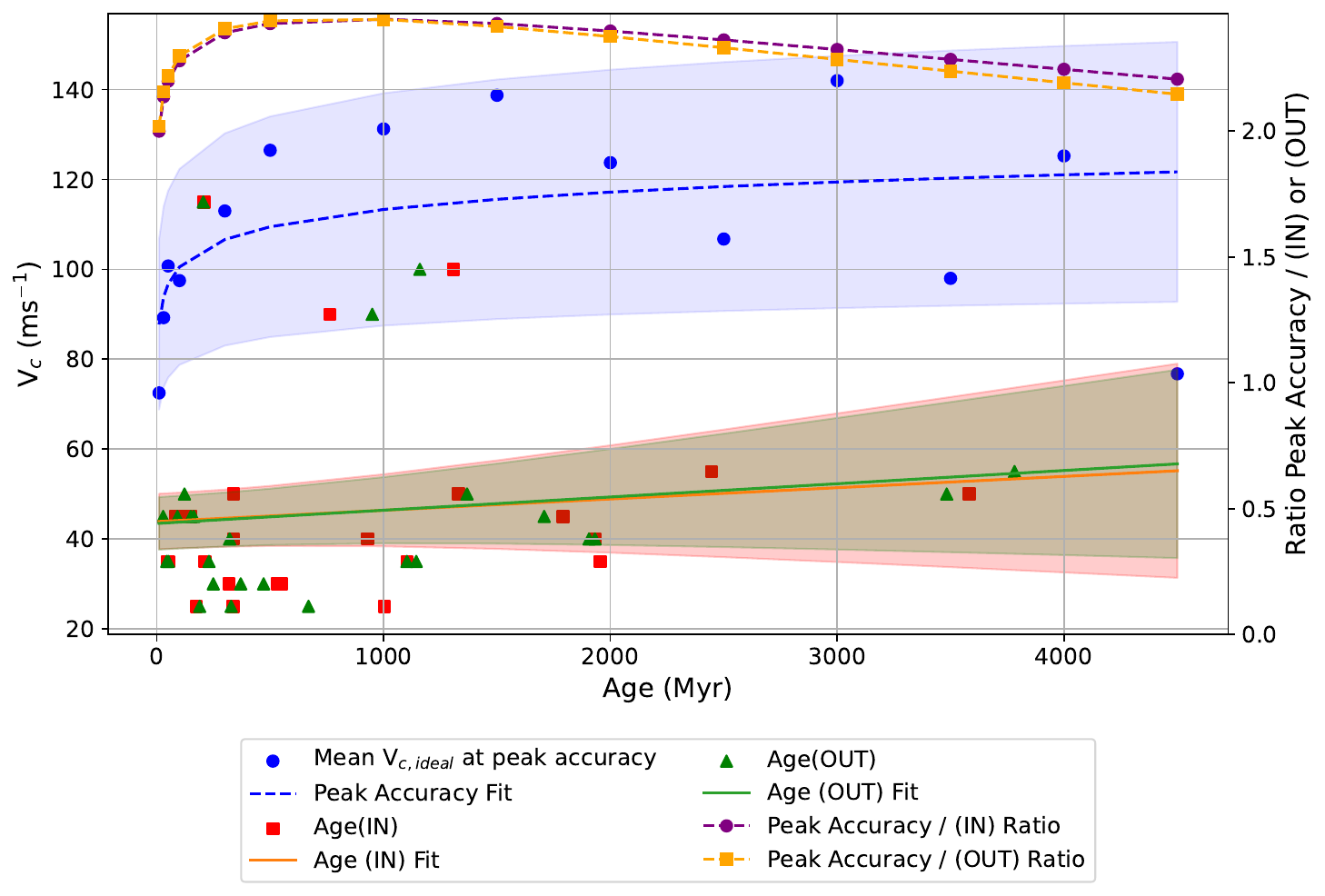}
    \caption{A comparison between the mean V$_{c}$ returned with our synthetic data and the fit of \citet{Spoto2015}'s ages and the V$_{c}$ from \citet{Nes2015, Nesvorn2024}. Shaded regions represent the 1-$\sigma$ uncertainty bounds. The x-axis represents the age of each family; the left y-axis is the $V_{c, \mathrm{ideal}}$, taken either from the literature for real families, or measured by us for synthetic; the right y-axis shows the ratio between the fits of measured $V_{c, \mathrm{ideal}}$ for synthetic families and literature values for equivalently aged real families.}
    \label{age_vcut}
\end{figure}
\citet{Spoto2015} provides two independent age estimates for each family by slope-fitting on both the sunward (``IN'') and the anti-sunward (``OUT'') side of the family V-shape. In Fig.~\ref{age_vcut} we compare our mean $V_{c, \mathrm{ideal}}$ at each age to those by \citeauthor{Spoto2015} by matching their derived ages to the corresponding cut-off velocity found by the HCM in surveys by \citet{Nes2015, Nesvorn2024}, a table of these results is presented in Appendix Table \ref{Vcut_fit}. We used least-squares regression as implemented in the {\tt SciPy} package \citep{2020SciPy-NMeth} to fit to all sets of age estimates as functions of $V_{c}$, calculating the respective uncertainties from the covariance matrix. Figure~\ref{age_vcut} shows that $V_{c, \mathrm{ideal}}$ for our synthetic families is 2-3$\times$ larger than families of the same age investigated by \citet{Spoto2015}. Our synthetic main belt is sparser and therefore characterised by longer distances between neighbouring asteroids than the real main belt so it is reasonable to expect that the HCM can return higher $V_{c,\mathrm{ideal}}$ values. However, the rate of $V_{c, \mathrm{ideal}}$ increase with age is different for the synthetic data than the $V_c$ values found for real families in the literature \citep{Nes2015, Nesvorn2024, Vokrouhlick2006}. For the synthetic families we see a tapering increase in mean $V_{c, \mathrm{ideal}}$, and the cause is either that our synthetic families are more dispersed than real families, or that the extremities of real families are not being captured by the HCM. The tapering reflects the 'fuzziness' described by \citet{Deienno2021}, in which the extremities disperse faster than the core, as the Yarkovsky drift rate $da/dt \propto D^{-1}$. This fuzziness limits $V_{c, \mathrm{ideal}}$, as the lower density extremities allow chains to form into the background and prevent accuracy increasing with $V_c$. For families aged 4.5 Gyr the fuzzy extremity region encroaches further into the core of the family and therefore chains are formed at lower $V_c$. 

\begin{figure}[h]
    \centering
    \includegraphics[width = \textwidth]{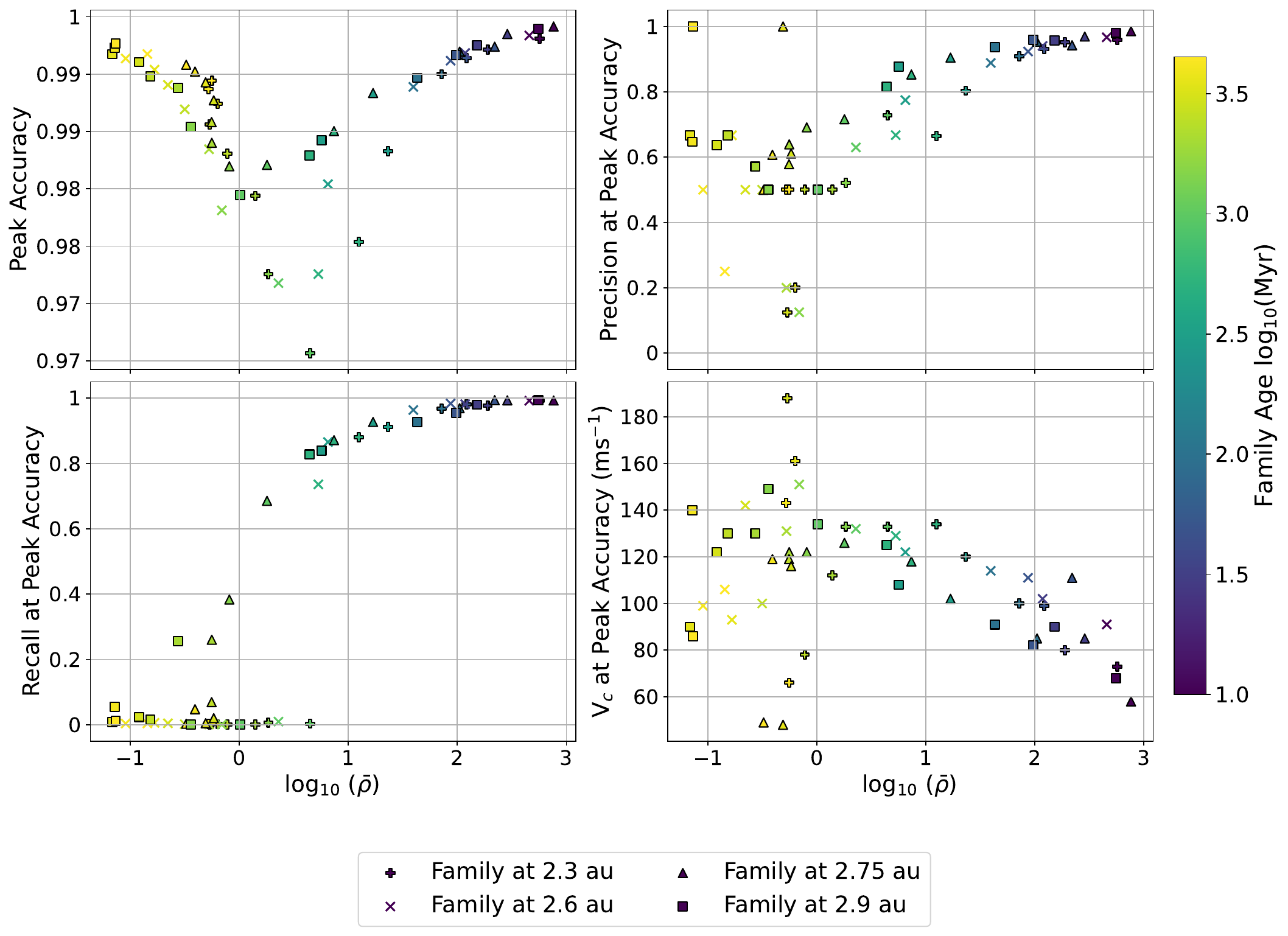}
    \caption{Peak accuracy (top left), precision (top right), recall (bottom left) and V$_c$ (bottom right) as functions of relative density. Families are colour coded by age.}
    \label{fig:rec_prec_rel_dens}
\end{figure}

The top left panel of Fig.~\ref{fig:rec_prec_rel_dens} shows peak accuracy as a function of relative density, $\bar{\rho}$. As $\bar{\rho}$ increases, so does the ability of the HCM to identify the family while minimising inclusion of interlopers. Here we find two distinct regimes, one where peak accuracy is maximised through inclusion of family members and the other where peak accuracy is maximised through exclusion of interlopers. The first regime applies to younger families or families in less dense regions of the synthetic belt, where accuracy increases with cut-off velocity and the rate at which family members are collected by the HCM is higher than that for background asteroids. In the second regime, accuracy is maximised by excluding interlopers so that background asteroids are picked up at equal or greater rate than family members, leading to diminishing returns in HCM efficiency outside of the family core. We find the transition occurs around $\bar{\rho} \sim 3$.

We note that peak accuracy increases for families with $\bar{\rho}\leq10$ and ages above $2$ Gyr. This is because in these older families often the HCM only recovers a few bodies from the family core before interlopers are captured and accuracy is reduced. However, in the artificial ageing process described in Section~\ref{simulating family depletion}, smaller family members are removed first so that the captured family core becomes a progressively larger portion of the family's total number, which inflates accuracy. Figure~\ref{fig:rec_prec_rel_dens}'s top right and bottom left panels show the precision and recall respectively of the HCM as a function of the relative density $\bar{\rho}$. The large spread of precision as this parameter decreases makes it less clear whether the peak accuracy is due to inclusion of family members or exclusion of interlopers. 
These results are independent of the location of the family within the synthetic belt. Less dense families show a negligible change in recall with respect to family orbital position, as the synthetic background is designed to match the number density of the pristine zone.

\begin{figure}[h]
    \centering
        \includegraphics[width=0.49\textwidth]{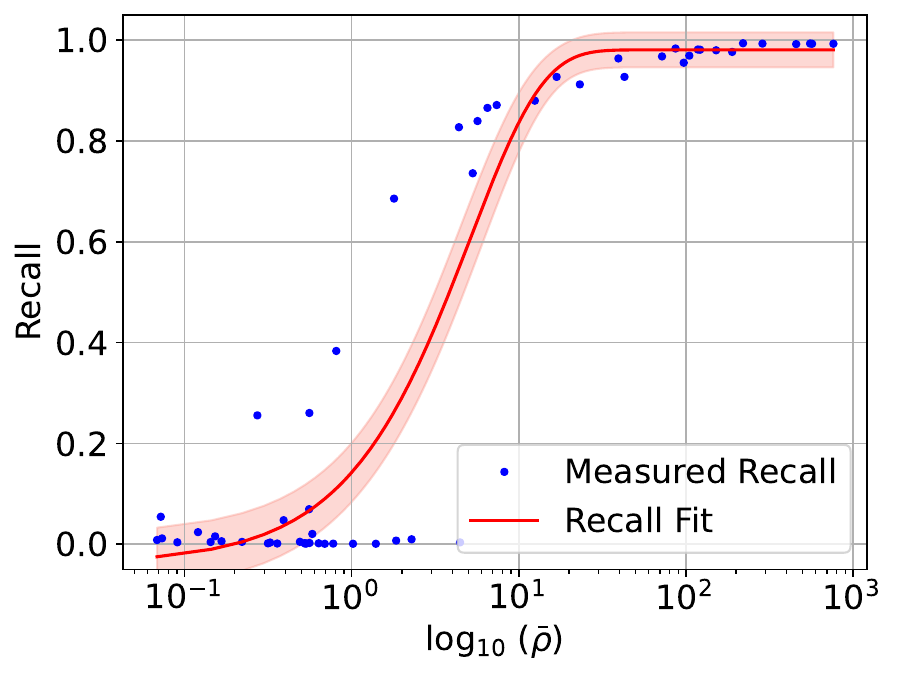}
        \includegraphics[width=0.49\textwidth]{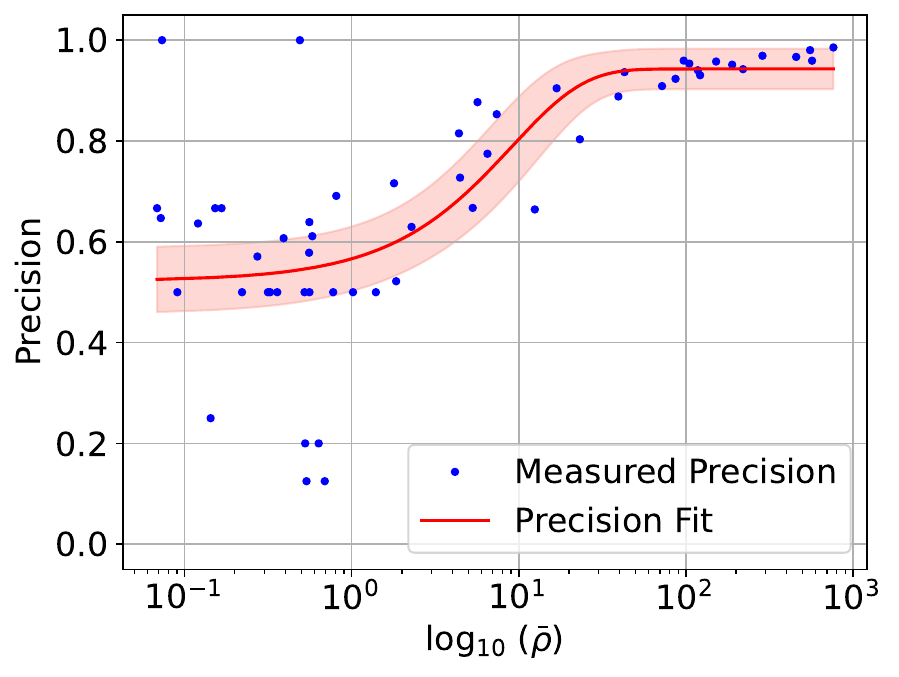}
    \caption{Recall (left panel) and precision (right panel) returned by the HCM at peak accuracy shown as a function of relative density. Fits to the data and associated uncertainties are represented in red.}
    \label{rec_prec_rel_dens}
\end{figure}

Figure~\ref{rec_prec_rel_dens} shows the variation of recall and precision as functions of $\bar{\rho}$. Low-$\bar{\rho}$ families rapidly lose their extremities and the majority of small bodies. This is reflected in Fig.~\ref{rec_prec_rel_dens} as a general increase in precision compared to recall. Precision remains high as the family cores are consistently captured, yet recall is affected by overall loss of family members. We used the {\tt curve\_fit} function from {\tt{SciPy}} \citep{2020SciPy-NMeth} to fit an inverse exponential to these data as functions of $\bar{\rho}$: 
\begin{equation}
    \mbox{Recall} = -0.95 e^{-0.20\bar{\rho}}+0.98
\end{equation}
\begin{equation}
    \mbox{Precision} = -0.32 e^{-0.07\bar{\rho}}+0.95    
\end{equation}
with statistical uncertainties provided by the expressions
\begin{equation}
    \sigma_{\mathrm{Recall}} = \sqrt{0.004e^{-0.39\bar{\rho}} + 0.002 \bar{\rho}^2 e^{-0.4\bar{\rho}} + 0.002}
\end{equation}
\begin{equation}
   \sigma_{\mathrm{Precision}} = \sqrt{0.001e^{-0.14\bar{\rho}} + 0.00003
 \bar{\rho}^2 e^{-0.14\bar{\rho}} + 0.0002}
\end{equation}
where numerical coefficients correspond to the square root of the respective diagonal elements of the parameter covariance matrix, see Appendix~\ref{Error Modelling}. 

Appendix Table~\ref{Precision_recall_prediction} shows the relation between relative density and either recall or precision, indicating that in order to recover the majority of family members, a family should be approximately 2-3$\times$ denser than the background it is situated in. If $\bar{\rho} \sim$1 then less than 20\% of a family is expected to be recovered. This is comparable though lower than the efficiency of the V-shape detection method found in \citet{Deienno2021} where it was noted that, when $\bar{\rho}$ drops below unity the detection efficiency drops to about 50\%. In addition, our fits suggest that a $\bar{\rho}$ value of $\sim$20 is needed to adhere to \citet{Migliorini1995}'s criterion of 10\% as the highest acceptable percentage of interlopers. 

In the real main belt, the observed distribution of asteroids is skewed by observational biases. \citet{Hendler2020} show that the observational completeness limit at absolute magnitude, $(H)$, decreases with heliocentric distance. This is seen with an outer-main belt that appears less densely populated than the inner-main belt \footnote{Verified using the MP3C catalogue, hosted by the Université Côte d'Azur. https://mp3c.oca.eu/}. The observational incompleteness in the outer-main belt limits the sample of known asteroids to larger bodies. In the context of families these larger bodies will be the ones closest to the core and therefore are less affected by dispersion, artificially increasing the measured $\bar{\rho}$. Family albedo will also bias real family measurements, as darker asteroids will suffer the same observational biases as objects further away. While more dispersed due to spatial gradients within the main belt, the measured $\bar{\rho}$ may still increase with a reduced background, which is expanded upon in Section \ref{reduced_background}. The increasing $\bar{\rho}$ of families of similar age with heliocentric distance makes the cores of outer-main belt families easier to recover with the HCM. This outcome has positive implications for current asteroid surveys, that it is expected that HCM surveys will return high-precision data, especially if additional pruning factors are included such as albedo or colour. Conversely, it is more likely that the recall measured in outer-main belt families will be overestimated. The inflated $\bar{\rho}$ is not resultant from recovery of all family members, but observational incompleteness. 

\subsubsection{The effect of initial ejection velocity}
In this work, the initial ejection velocity of the synthetic families was kept constant, at 20 m$\mbox{s}^{-1}$. Still, our results can be applied to real families with varying initial ejection velocities. A larger initial ejection velocity will disperse a family more, and this reduces $\bar{\rho}$. In our results we see that the rate of increase in $V_{c, \mathrm{ideal}}$ is greatly reduced for families older than 300 Myr. By this age the Yarkovsky effect has already significantly dispersed the edges of the family and effect of initial ejection velocities on $\bar{\rho}$ will be negligible. For younger families the initial ejection will be a much more significant factor in $\bar{\rho}$, and we therefore expect that the higher initial ejection velocity a family has, the harder it will be for the HCM to recover its bodies.

\subsection{Effect of reducing the background number density}\label{reduced_background}
As a family ages it becomes sparser relative to the background \citep{Spoto2015}. To check if the HCM is inherently biased against the older families, we artificially increased the relative density for families older than 2 Gyr by reducing the background population density. In our experiment, each background asteroid was assigned a random integer from 1 to the total number of background objects and distributed uniformly over that range. The asteroid with the corresponding number, or closest via rounding, was then removed from the population. In this way, we maintained an evenly spread distribution of background asteroids, %
The background was reduced to 5\% of its original population in increments of 5\%, and to 0.1\% of original population in increments of 0.1\%.  The HCM was then applied to every combination of background and family. 

\begin{figure}
	\includegraphics[width = \textwidth]{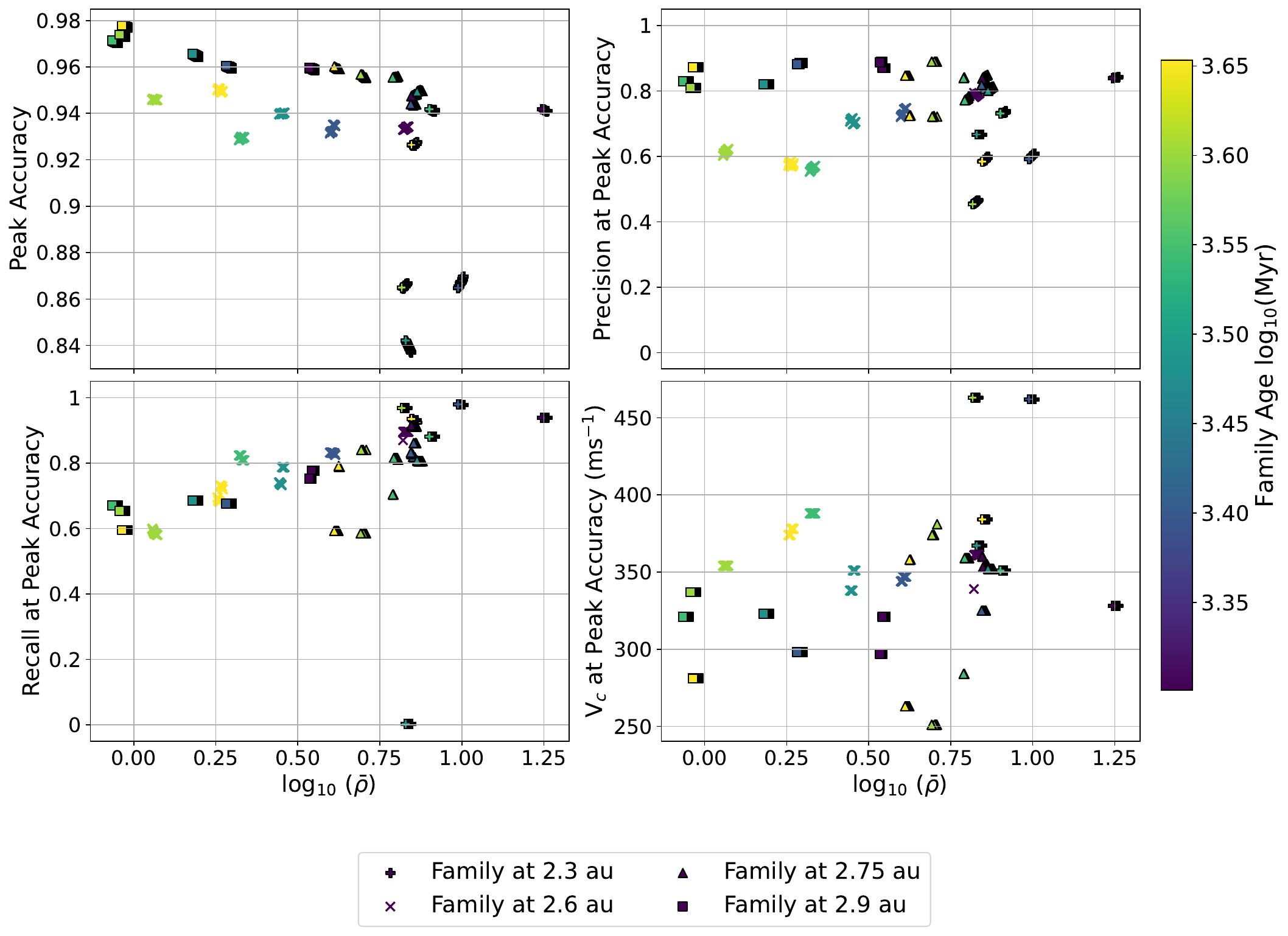}	
	\caption{Peak accuracy (top left), precision (top right), recall (bottom left) and V$_c$ (bottom right) as a function of relative density for families placed against a reduced density background. Individual families are colour-coded by age.} 
	\label{lowp}%
\end{figure}

The outcome of this exercise is presented in Fig.~\ref{lowp}. Compared to recall (bottom left panel), precision at peak accuracy (top right panel) appears insensitive to relative number density. Precision in particular depends on whether the closest asteroid to the parent body was a family member or a background object. In the latter case, the families would recover $\leq$$10$ members before accuracy was reduced. As $\bar{\rho}$ increases from $1$ to $10$, recall increases from $\sim$$0.6 $ to $\sim$$0.85$, similar to what was seen with younger families in the runs with full density backgrounds. The fact that the HCM recovers more family members in these reduced density backgrounds signifies that the reduction in efficiency for older families is a result of low $\bar{\rho}$ rather than an inherent bias of the algorithm.

\subsection{Family volume retention}
Ideally the HCM recovers most of the aggregate mass within a family, as well as the number of family asteroids. Here we test this by using volume as a proxy for the mass and by assuming that all family members are spherical and have the same bulk density as the parent body. Volume retention was quantified by the fraction of the total family volume recovered at the current family age. Loss of volume due to collisional or dynamical depletion was not considered. With an SFD modelled after the Erigone family it is expected that the majority of the volume would be retained by the largest body 163 Erigone, as this asteroid contains $\sim83 \%$ of the volume of the family.

\begin{figure}[h] 
	\centering 
	\includegraphics[width=0.9\textwidth]{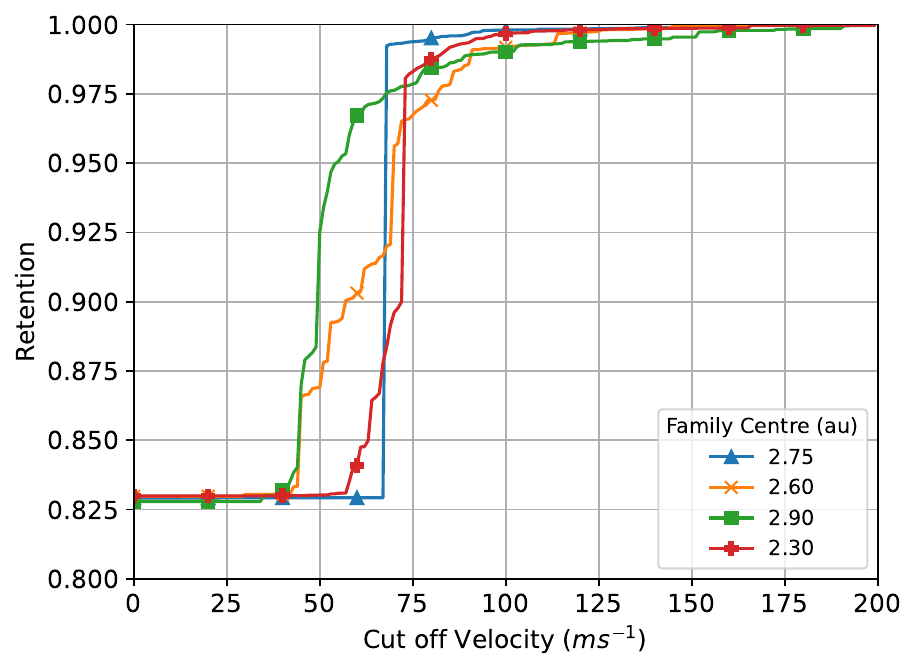}	
	\caption{Volume retention as function of the cut-off velocity. Each curve represents one of four synthetic families aged to 100 Myr.} 
	\label{Vcut_reten}%
\end{figure}

Figure~\ref{Vcut_reten} (see also Appendix Table~\ref{original_frac}) shows that parent bodies in the synthetic families contain approximately $83 \%$ of the total family volume. Volume retention is however reduced as families are aged and more of the extremities are lost. In cases where $\bar{\rho}<$10 the family volume captured by the HCM contained only the core bodies closest to the parent asteroid, suggesting that the family volume loss begins at the extremities dominated by smaller objects. %

As with $V_c$, we used least-squares regression to fit the relation between retention and $\bar{\rho}$:
\begin{equation}
\mbox{Retention} = 0.0266\bar{\rho} + 0.9360
\end{equation}
\begin{equation}
\sigma_{\mathrm{Retention}}= \sqrt{0.0041^2 \bar{\rho}^2 -0.004^2\bar{\rho} + 0.006^2}
\end{equation}

\begin{figure}[h]
	\centering 
	\includegraphics[width=\textwidth]{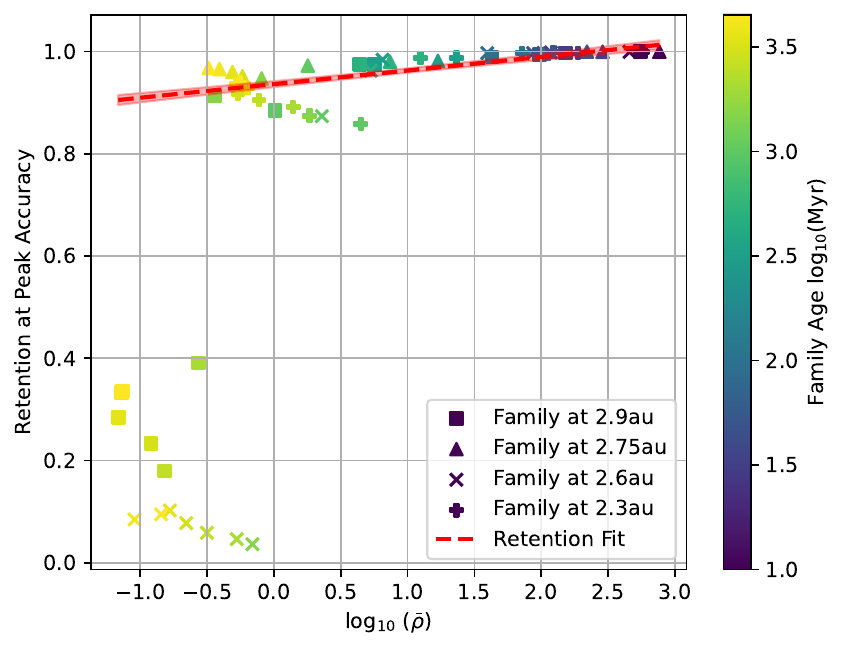}	
	\caption{Volume retention at peak accuracy as function of relative density. Fits to the data and associated uncertainties are represented in red.} 
	\label{reten_rel_den}%
\end{figure}

In the synthetic families centred at 2.6 au and 2.9 au the parent bodies were not captured by the HCM when the age becomes larger than 2 Gyr. We excluded these families from our fit, as the reduction in retention is an artefact of the depletion process described in Section \ref{simulating family depletion}. For these families the original parent body was removed from the family. Since retention was measured as a fraction of the remaining bodies the loss of smaller bodies is much more significant in this scenario. In reality the loss of a parent would be resultant from a disruption event, and would create a new cluster of fragments within the original. Figure~\ref{reten_rel_den} shows that the affected synthetic families have reduced volume retention but, for the affected families, this does not result in a statistically significant reduction in either recall or accuracy. This suggests that, for collisionally-generated families in the catastrophic disruption regime where 50\% or more of the parent body mass is ejected, the HCM will perform as efficiently as with families in the cratering regime where less than 50\% of the parent body mass is ejected. However, this is assuming that the catastrophically disrupted system has a similar SFD to the Erigone family. 

\section{Summary and conclusions}
In this work we investigated the efficiency of the classical HCM algorithm in detecting asteroid families. The primary factor that causes the HCM to exclude an asteroid from a family is the relative volume density $\bar{\rho}$ at the location of the family. We found that, when $\bar{\rho}\sim 1$ and the background density is similar to the family density as is the case for older asteroid families, the HCM performs poorly. If we then artificially reduce the background density in those older families, HCM efficiency increases. We conclude that there is no inherent bias of the HCM against older families; rather, older families are more dispersed and blended into the background, making them harder to recover by the HCM.

Loss of HCM efficiency is primarily caused by misclassification of family members at the low-density outer extremities of the family. To recover $\sim$50\% of family members, the family should be $\sim$4$\times$ denser than the background. At the same time, HCM efficiency was not as affected by background asteroids being misclassified as family asteroids. In fact, it was not uncommon that recovered families, while drastically reduced in number, consisted nearly exclusively of family members. This suggests that halos are made up of those family asteroids far from the family centre that are now mixed in with background asteroids at similar number density. 

 Our study indicates that, for most families, the majority of family mass (or volume if we assume a uniform bulk density among family asteroids) is recovered by the HCM. As the majority of family mass is contained by the largest bodies at the core of each family, the HCM did not suffer a reduction in efficiency in the scenarios where the parent asteroid was not recovered. However, the sample size of the recovered families in those cases was limited. Further experiments with an expanded pool of synthetic families would be a useful future exercise. Here all the generated synthetic families were based upon the Erigone family and injecting a variety of family properties into the simulations could help gain additional perspective on the HCM's robustness. 

Our findings also highlight the HCM's susceptibility to chaining effects in high-density regions of the main belt, a known limitation of single-linkage clustering. Alternative implementations of the HCM, with complete or average-linkage clustering and the same distance metric, could improve the HCM as a family detection tool. Answering the question whether modifying the linkage style leads to significant improvement will be the subject of future work. Additionally, separate clustering algorithms such as {\tt K-means}, {\tt DBScan} and neural network-based clustering offer promising alternatives to complement traditional HCM-based methods. 

\section*{Acknowledgements}
This research was supported by the Science, Technology, and Facilities Council (STFC) UK. This work is based on data provided by the Minor Planet Physical Properties Catalogue (MP3C) of the Observatoire de la Côte d'Azur, https://mp3c.oca.eu. This research has made use of data and/or services provided by the International Astronomical Union's Minor Planet Center. M. D. acknowledges support from the French National Research Agency (ANR-18-CE31-0014) project Origins. Astronomical research at the Armagh Observatory \& Planetarium is grant-aided by the Northern Ireland Department for Communities (DfC). We would like to thank Ciarán Furey and Michael Stroet for their comments and suggestions for this work.

\bibliographystyle{cas-model2-names}
\bibliography{bibfile}

\appendix

\section{Predictions from the numerical fits}
Here we tabulate the results of the fits described in Section \ref{Results}. Table~\ref{Vcut_fit} lists the predicted $V_c$ as a function of the age of the family. We label our fit of the mean $V_{c, \mathrm{ideal}}$ at peak accuracy as $V_{c, \mu}$. The results from fitting the sunward (IN) and anti-sunward (OUT) V-shape age predictions by \citet{Spoto2015}'s and \citet{Nes2015, Nesvorn2024} $V_c$ estimates are labelled $V_{c, IN}$ and $V_{c, OUT}$, respectively.

Table~\ref{Precision_recall_prediction} lists the predicted precision and recall with respect to asteroid relative density from the fits presented in Fig.~\ref{rec_prec_rel_dens}. Finally, Table~\ref{original_frac} lists the fraction of each synthetic family's volume accounted for by the parent body. The SFD of each family was that of the (163) Erigone family.
\begin{table}[b]
\centering
\caption{Age and optimum cut-off velocity for the synthetic families in this work, compared to fitted values for similar-age families in \citet{Spoto2015}, with 1-$\sigma$ uncertainties.}
\begin{tabular}{l c c c}
\hline
Age (Myr) & V$_{c,\mu}$ (m\,s$^{-1}$) & V$_{c, IN}$ (m\,s$^{-1}$) & V$_{c,OUT}$ (m\,s$^{-1}$) \\
\hline
10 & $87.7420 \pm 18.9590$ & $43.8855 \pm 6.1809$ & $43.4727 \pm 5.8628$ \\
30 & $93.8485 \pm 20.1295$ & $43.9358 \pm 6.1826$ & $43.5317 \pm 5.8642$ \\
50 & $96.6878 \pm 20.7960$ & $43.9861 \pm 6.1860$ & $43.5906 \pm 5.8669$ \\
100 & $100.5406 \pm 21.8077$ & $44.1117 \pm 6.2018$ & $43.7380 \pm 5.8797$ \\
300 & $106.6470 \pm 23.6278$ & $44.6144 \pm 6.3684$ & $44.3274 \pm 6.0143$ \\
500 & $109.4864 \pm 24.5505$ & $45.1171 \pm 6.6890$ & $44.9168 \pm 6.2749$ \\
1000 & $113.3391 \pm 25.8677$ & $46.3737 \pm 8.0229$ & $46.3903 \pm 7.3746$ \\
1500 & $115.5928 \pm 26.6691$ & $47.6304 \pm 9.8527$ & $47.8639 \pm 8.9108$ \\
2000 & $117.1918 \pm 27.2501$ & $48.8870 \pm 11.9527$ & $49.3374 \pm 10.6971$ \\
2500 & $118.4322 \pm 27.7074$ & $50.1437 \pm 14.2036$ & $50.8110 \pm 12.6277$ \\
3000 & $119.4456 \pm 28.0851$ & $51.4003 \pm 16.5439$ & $52.2845 \pm 14.6458$ \\
3500 & $120.3024 \pm 28.4072$ & $52.6570 \pm 18.9405$ & $53.7581 \pm 16.7196$ \\
4000 & $121.0446 \pm 28.6882$ & $53.9136 \pm 21.3744$ & $55.2316 \pm 18.8308$ \\
4500 & $121.6993 \pm 28.9375$ & $55.1703 \pm 23.8343$ & $56.7052 \pm 20.9681$ \\
\hline
\end{tabular}
\label{Vcut_fit}
\end{table}
\begin{table}[b]
\caption{A selection of relative densities and predicted recall and precision values with 1-$\sigma$ uncertainties.}
\label{Precision_recall_prediction}
\label{prec_rel_dens}
\centering
\begin{tabular}{l c c c} 

\hline
Relative density & Recall & Precision \\ \hline
1 & $0.1423 \pm 0.0586$ & $0.5662 \pm 0.0640$ \\
2 & $0.2910 \pm 0.0651$ & $0.6056 \pm 0.0672$ \\
3 & $0.4134 \pm 0.0705$ & $0.6409 \pm 0.0718$ \\
4 & $0.5140 \pm 0.0734$ & $0.6725 \pm 0.0763$ \\
5 & $0.5968 \pm 0.0738$ & $0.7008 \pm 0.0799$ \\
10 & $0.8362 \pm 0.0590$ & $0.8035 \pm 0.0841$ \\
50 & $0.9808 \pm 0.0347$ & $0.9413 \pm 0.0405$ \\
100 & $0.9809 \pm 0.0347$ & $0.9430 \pm 0.0403$ \\
\hline
\end{tabular}
\end{table}
\begin{table}[b]
\centering
\caption{Fraction of total family volume contained within the parent before the family is artificially aged.}
\begin{tabular}{l c c c} 
 \hline
Family Location (au) & Original Parent Volume Fraction\\
 \hline
2.3                & 0.8291      \\
2.6                & 0.8290      \\
2.75               & 0.8292      \\
2.9                & 0.8278      \\
 \hline
\end{tabular}
\label{original_frac}
\end{table}

\section{Error Modelling}\label{Error Modelling}
The error propagation formula for a triparametric quantity y$=$y(a,b,c) is
\begin{equation}
    \sigma_y = \sqrt{\left(\frac{\partial y}{\partial a}\right)^2 \sigma_{a}^2 + \left(\frac{\partial y}{\partial b}\right)^2 \sigma_{b}^2 + \left(\frac{\partial y}{\partial c}\right)^2 \sigma_{c}^2}
\end{equation}
To compute $\sigma$, we use the fit covariance matrix $K$ of the vectors of relative density, $\vec{\rho}_{\text{rel}}$, and of recall (as an example). This was obtained using the {\tt NumPy} package \citep{harris2020array}.
\begin{equation}
    K_{\rho, \text{recall}} = \text{cov}(\vec{\rho}_{\text{rel}}, \vec{\text{recall}})
\end{equation}
The diagonal elements of the covariance matrix provide the parameter uncertainties:
\begin{equation}
    \sigma_{a, b, c} = \sqrt{\text{diag}(K_{\rho, \text{recall}})}
\end{equation}
The best fit to our data was given by an inverse exponential function:
\begin{equation}
    y = a e^{-bx} + c
\end{equation}
The partial derivatives of this function are:
\begin{align}
\frac{\partial y}{\partial a} &= e^{-bx} \\
\frac{\partial y}{\partial b} &= -a x e^{-bx} \\
\frac{\partial y}{\partial c} &= 1
\end{align}
Substituting these into the error propagation formula gives:
\begin{equation}
    \sigma_{y} = \sqrt{e^{-2bx} \sigma_a^2 + a^2 x^2 e^{-2bx} \sigma_b^2 + \sigma_c^2}
\end{equation}

This process was identical for the calculations of precision.

\section{Kernel Density Estimation}\label{KDE}

The measurements of density using the rectangular box method, described in Section \ref{Asteroid Density}, can be biased by secular resonance diffusion, where asteroids are dispersed in $e$ and $i$. This predominantly affects smaller asteroids at the edge of the family and can bias box counts. To cross-check our results we implemented a kernel density estimation (KDE) and measured precision and recall with respect to the new measured $\bar{\rho}$. We then compare these results to the rectangular box method. We implemented the KDE using the {\tt Scikit-learn} package \citep{scikit-learn}.

The KDE probability density of $N$ points $\mathbf{x}_i = (a_i,e_i,i_i)$ in the three proper element axes is estimated as

\begin{equation}\label{eq:kde_standard}
\hat{p}(\mathbf{x}) = \frac{1}{N\,h^3} \sum_{i=1}^{N} K \left(\frac{\mathbf{x}-\mathbf{x_i}}{h}\right)
\end{equation}
where $h$ is the bandwidth of the kernel.

To obtain the number density as points per unit volume, like with the rectangular box method, the KDE is multiplied by the number of bodies:

\begin{equation}\label{eq:kde_number}
\rho = N\hat{p}(\mathbf{x}) = \frac{1}{\,h^3} \sum_{i=1}^{N} K \left(\frac{\mathbf{x}-\mathbf{x_i}}{h}\right)
\end{equation}

As family spread is anisotropic in orbital element space each axis, $(a, e, i)$, was scaled by multiplying each axis by $\sigma_{f(a, e, i)}$. KDE density was then estimated over this scaled space, and rescaled to the original space by dividing by the Jacobian of $\sigma_{f(a, e, i)}$. 

As with the box method, the background is measured in two volumes located between $3\sigma_a$ and $5\sigma_a$ on both sides from the family centre, $(a_\mu,e_\mu,i_\mu)$, and restricted to the same $e$–$i$ limits. 

To find the ideal bandwidth a grid-search cross-validation was implemented for each family, with $h$ values ranging from $0.1 - 1$. For each $h$ a KDE is fit on 3 subsets of the family, and a mean is taken. The mean of the log of the subsets is known as the ``mean log-likelihood: 

\begin{equation}
    \mathcal{L}(h) = \langle \sum \log(\hat{\rho}(\mathbf{x_i}))\rangle
\end{equation}

The $h$ that maximised this value was then used as the ideal bandwidth for the KDE on each family, $h_{f, ideal}$. We then measured $\bar{\rho}$ for each family and fit a curve in the same manner as the rectangular box method previously. 

\begin{figure}[h]
    \centering
        \includegraphics[width=0.49\textwidth]{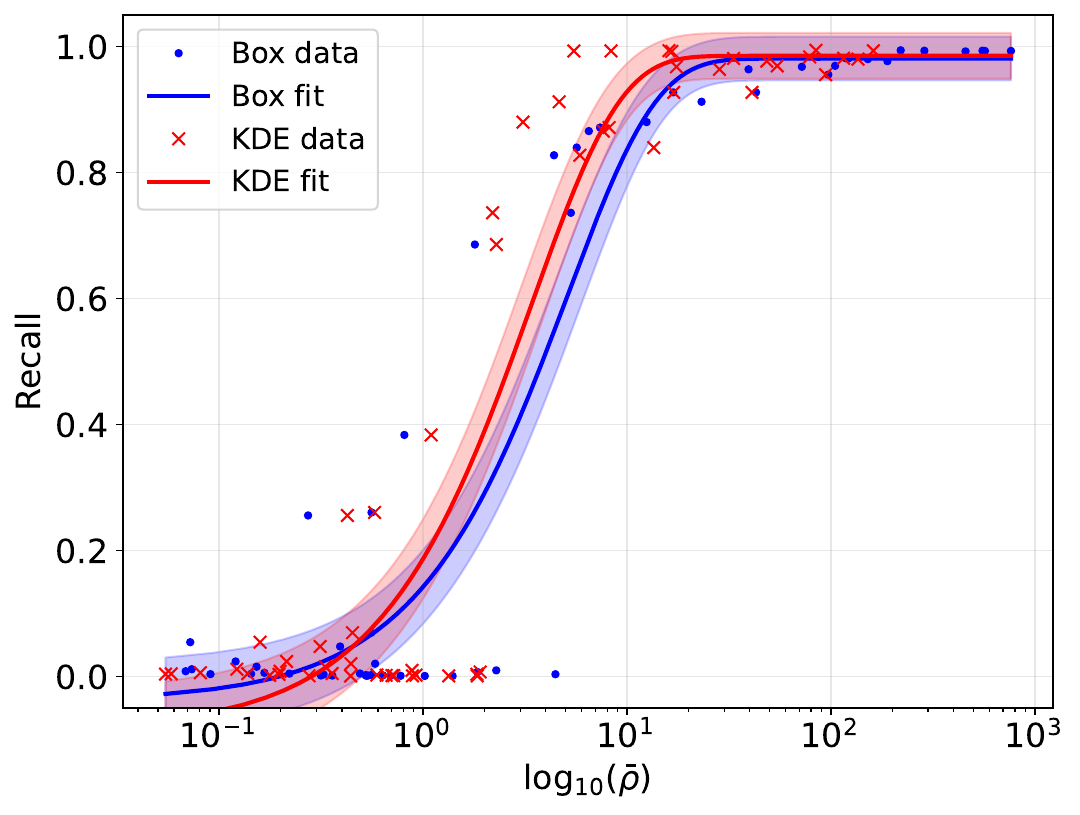}
        \includegraphics[width=0.49\textwidth]{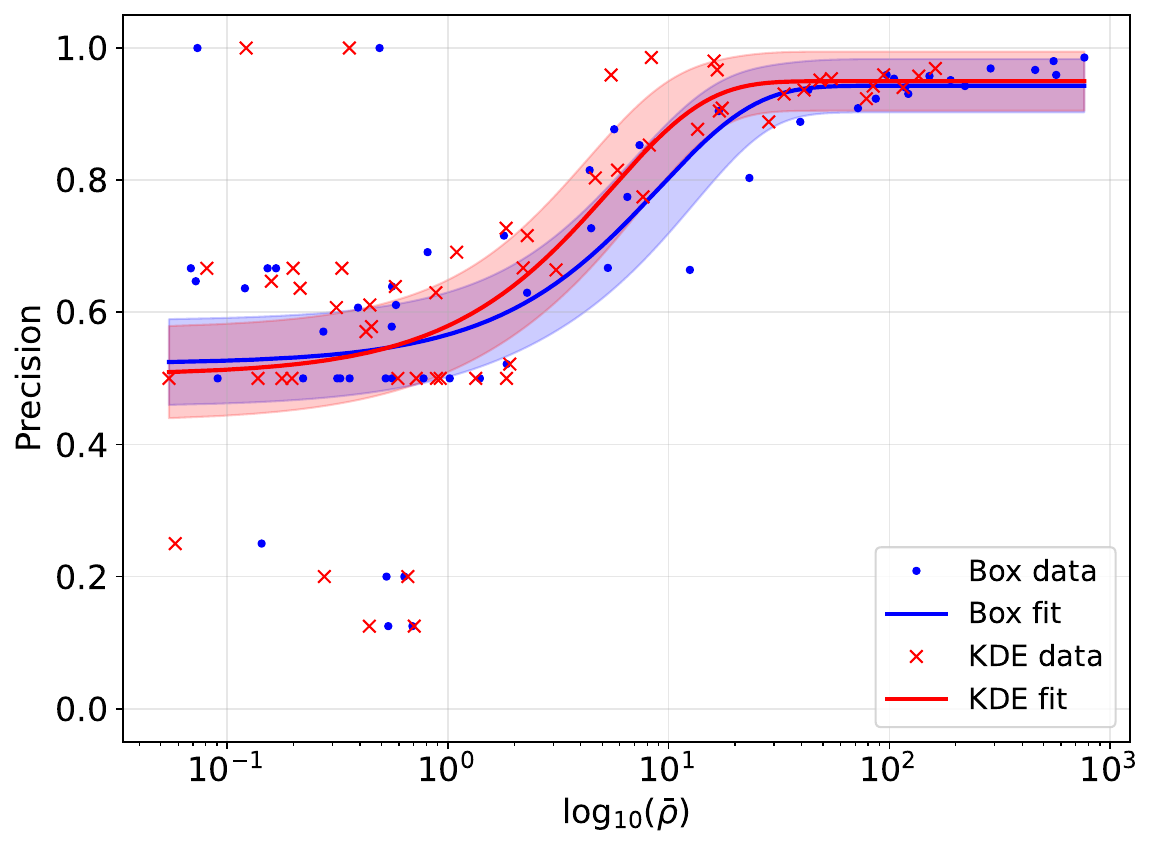}
    \caption{Recall (left panel) and precision (right panel) returned by the HCM at peak accuracy shown as a function of relative density. Where relative density is measured through two methods: The rectangular box as described in Section~\ref{Asteroid Density}, and Kernel Density Estimation (KDE). Fits to the data and associated uncertainties are represented in blue and red respectively.}
    \label{compare_dens_method}
\end{figure}

We fit our new curves of recall and precision as:

\begin{equation}
\mbox{Recall} = -1.0705\, e^{-0.2932\,\bar{\rho}} + 0.9852 
\end{equation}

\begin{equation}
\mbox{Precision} = -0.4448\, e^{-0.1827\,\bar{\rho}} + 0.9499
\end{equation}

We see in Fig.~\ref{compare_dens_method} that, when measured using KDE, we can see a slight improvement in the performance of the HCM as a function of $\bar{\rho}$. To recover 50 \% of family members the density needed is closer to $\sim$2$\times$, rather than $\sim$3-4$\times$ as before. To keep within the criterion set by \citet{Migliorini1995} a $\bar{\rho} \sim 10$ is required. This provides a good corroboration to the rectangular box predictions, and reinforces the conclusion that the performance of the HCM is largely dictated by $\bar{\rho}$.

\printcredits

\end{document}